\documentclass{article}

\usepackage{PRIMEarxiv}

\usepackage[utf8]{inputenc} 
\usepackage[T1]{fontenc}    
\usepackage{hyperref}       
\usepackage{url}            
\usepackage{booktabs}       
\usepackage{amsfonts}       
\usepackage{nicefrac}       
\usepackage{microtype}      
\usepackage{lipsum}
\usepackage{fancyhdr}       
\usepackage{graphicx}       
\usepackage{subcaption}
\graphicspath{{media/}}     
\graphicspath{{media/}{img/}}

\usepackage{placeins}
\title{The Hidden Domain Model: A Generative Benchmark for Domain Model Reconstruction from Incomplete Requirements
\thanks{\textit{\underline{Citation}}: 
\textbf{Shenoy el al. The Hidden Domain Model: A Generative Benchmark for Domain Model Reconstruction from Incomplete Requirements, 20 pages, 2026, DOI: arXiv.XXXX.XXXXX [cs.SE]}} 
}

\author{
  Manthan Venkataramana Shenoy, Nadeesh Fernando \\
  TU Clausthal, Clausthal-Zellerfeld, Germany\\
  \texttt{\{givenname.familyname\}@tu-clausthal.de} \\
   \And
  Giacomo Garaccione \\
  Politecnico di Torino, Turin, Italy\\
  \texttt{giacomo.garaccione@polito.it} \\
   \And 
  Vasiliy Seibert, Ahmad Hatahet, Stefan Wittek, Adina Aniculaesei, Andreas Rausch \\
  TU Clausthal, Clausthal-Zellerfeld, Germany\\
  \texttt{\{givenname.familyname\}@tu-clausthal.de} \\
}

\begin{document}
\maketitle

\begin{abstract}
Domain models are central to requirements engineering, yet automated extraction approaches are hard to compare, because stakeholder descriptions are typically incomplete and existing corpora are fixed and offer little control over case characteristics. This paper presents a generative benchmark that derives a reference domain model and an incomplete stakeholder description from the same concrete model. It comprises 1,008 such pairs, built from reusable product-line fragments and generated with GPT-4, and scores extracted models by completeness and precision against the hidden reference. We demonstrate the benchmark with four generators, one rule-based and three LLM-based. The rule-based generator reaches 4.6\% overall completeness, against 53.9 to 55.7\% for the LLM-based generators. Among the LLM-based generators, overall completeness is similar, but precision differs strongly: the agent-based generator is far more precise on classes and associations than the multi-step iterative generator, which generates many elements absent from the reference. Completeness decreases with reference-model size for every generator, and the ranking of the LLM-based generators changes between small and large models. An error analysis shows that found associations are often modeled with wrong types, multiplicities, or names. An agreement study finds that a deterministic and an LLM-based evaluator produce nearly identical scores, though they disagree on syntactic error codes. The benchmark suits comparing approaches over many cases rather than grading a single model, and it can be extended with new product mappings or fragments.

\end{abstract}


%
\section{Introduction}
\label{sec:introduction}





\paragraph{Motivation.} Requirements engineering typically starts with eliciting requirements from system stakeholders. They provide natural-language descriptions, which contain valuable domain knowledge: stakeholders identify relevant concepts, explain their purpose, and often illustrate them with concrete examples. A central goal of elicitation is for stakeholders to reach a shared understanding of the problem domain. In \emph{Domain-Driven Design} (DDD), this understanding is built collaboratively by system stakeholders, e.g., domain experts, analysts, and developers, who refine it over multiple iterations and establish an ubiquitous language: a shared vocabulary of domain concepts and the relationships that matter to the stakeholders~\cite{evans2004,vernon2013}. These concepts and the relationships between them are later captured in a domain model, typically using the syntax of UML class diagrams. UML class diagrams are precise and widely understood by software developers, so the resulting model can serve both as a foundation for building the system and as a basis for communication between stakeholders~\cite{evans2004}.

Stakeholder descriptions, however, reveal only the tip of the \emph{requirements iceberg}~\cite{berry2004}. In their description of the system, stakeholders usually use concrete examples to illustrate abstract concepts, leave familiar facts unstated, omit relationships they consider obvious, and sometimes give conflicting accounts~\cite{mendez2017}. For example, a retailer who names two cameras may leave open whether their differences require distinct product types. Producing a domain model from these descriptions therefore requires domain knowledge and abstraction, not merely mapping nouns from the text onto diagram elements.
Assisting with or even automating domain modeling has great potential in increasing quality and reducing cost, and approaches based on Large Language Models (LLMs) are increasingly used for it~\cite{camara2023}. Yet their outputs are hard to compare, because no shared, reproducible evaluation exists.

\paragraph{Problem Statement.} The primary research question (RQ) of this work is: 

\emph{\textbf{Primary RQ:} How can the quality of reconstructed domain models be systematically evaluated?} 

Answering it requires cases in which the reference domain model is known and the stakeholder description is realistically incomplete. We therefore generate incomplete stakeholder descriptions paired with reference domain models at scale, so that extraction approaches can be evaluated reproducibly against the same hidden reference. To structure the evaluation, we address four research questions:

\paragraph{Research Questions.} To structure the evaluation, we address four research questions.

\textbf{RQ1 (Quality):} How completely and precisely does an approach capture the reference concepts, attributes, and relationships? 

\textbf{RQ2 (Error Types):} Which types of errors do the approaches make in the models they produce? 

\textbf{RQ3 (Domain Model Size):} How does performance vary with the size of the reference model? 

\textbf{RQ4 (Agreement):} How well does an LLM-based evaluator agree with a deterministic evaluator on completeness, precision, and error reports? 

\paragraph{Contributions.} This work makes the following contributions.
\begin{enumerate}
  \item \textbf{Benchmark.} A generative pipeline that combines reusable product-line fragments into product-line domain models, instantiates them into concrete domain models, derives a reference domain model from each by rule-based abstraction, and produces a stakeholder description by LLM prompting. The resulting benchmark comprises 1,008 pairs of natural-language stakeholder descriptions and PlantUML reference domain models, covering 63 structural configurations and 16 product mappings.
  \item \textbf{Metric.} An extension of the completeness metric of Garaccione et al.~\cite{garaccione2026} with precision per element type, that compares an extracted domain model against the hidden reference domain model. 
The approach under evaluation receives only the stakeholder description as input.
  \item \textbf{Evaluation.} A demonstration of the benchmark with four approaches (rule-based, few-shot, multi-step iterative, and agent-based), all evaluated under the same protocol. The evaluation addresses quality (RQ1), error types (RQ2), and the effect of reference-model size (RQ3). Three human modelers, scored under the same protocol five stakeholder descriptions, four of which are analyzed, provide a descriptive reference point.
  \item \textbf{Agreement study.} An analysis of how well LLM-based evaluation agrees with deterministic evaluation in scores and error reports (RQ4).
\end{enumerate}

Section~\ref{sec:related-work} reviews the related work. Section~\ref{sec:solution-concept} defines the benchmark by describing its dataset, metric, and domain model extraction task. Section~\ref{sec:evaluation-setup} presents the evaluation setup, and Section~\ref{sec:results} discusses the results with respect to the four research questions. Section~\ref{sec:threats-to-validity} examines threats to validity, and Section~\ref{sec:conclusions-future-work} concludes the paper and outlines directions for future work.

%
%
\section{Related Work}
\label{sec:related-work}
%




This section reviews prior work on extracting domain models from requirement descriptions, on evaluating such approaches, and on the datasets and metrics used to judge the results.

Traditionally, heuristic rule-based methods~\cite{abdelnabi2020,ahmed2022} have been formulated to analyze requirement descriptions given in natural language text using tools such as the Stanford CoreNLP API~\cite{stanford2023corenlp}, and subsequently apply rules to extract entities and meaningful relationships between them. However, these approaches are increasingly being surpassed by modern methods that rely on LLMs~\cite{camara2023}.

In contrast to code generation, measuring the performance of LLMs for software modeling tasks has been neglected~\cite{camara2023}. A benchmark, similar to Stanford’s HELM Framework~\cite{helm2024}, that consists of a clearly defined software modeling task, a publicly available dataset and metric, would help the research community by providing a common ground for healthy competition. The literature has repeatedly called for such a benchmark, so that different methods can be compared against a standardized challenge and variations in performance can be measured. For example, Ahmed et al.~\cite{ahmed2022} argue that a benchmark dataset and both quantitative and qualitative metrics for evaluating the transformation of natural language into UML would benefit the community. Similarly, C{\'a}mara et al.~\cite{camara2024} stress that the field urgently needs robust methodologies for standardizing how the quality of LLM-generated outputs is assessed in software engineering tasks.


Rule-based approaches to domain model extraction map linguistic patterns to candidate classes, attributes, and relationships~\cite{abdelnabi2020}. With LLMs, Chen et al.~\cite{chen2023} studied extraction from domain descriptions, while Yang et al.~\cite{yang2024} divided the task into steps and used feedback to revise individual model elements. Early experiments with ChatGPT documented semantic errors~\cite{camara2023}. Calamo et al.~\cite{calamo2026} subsequently examined how modeling quality varies with the LLM and the prompting strategy. Differences also arise in the design of the approaches themselves: even with the same LLM, two approaches can differ in how they identify concepts and check relationships.


Comparing approaches across studies is difficult when the cases or scoring rules differ~\cite{ahmed2022,camara2024}, which makes shared datasets and metrics central to benchmarking. The user-story collection \cite{req_dataset} contains more than 1,000 texts but does not supply paired domain models. The Golden UML Modelset \cite{verbruggen2025} provides curated text--model pairs, and Seibert et al.~\cite{seibert2026a} combine 45 of them with eight further cases in an extraction benchmark. These corpora, however, do not offer controlled variation in what a stakeholder description reveals about a known domain. Similarity measures also make different assumptions about structure and terminology. Available approaches include semantic and structural class-diagram metrics~\cite{fauzan2021} and model assessment that combines text embeddings with graph comparison~\cite{chen2024}. A survey of 28 papers on UML similarity~\cite{triandini2022} finds that most papers address class diagrams (20 papers), with fewer addressing sequence (7), state (4), use case (3), activity (2), and deployment, interaction, and object diagrams (1 each). The authors conclude that these diverse methods need to be tested in ways that reveal their respective strengths and weaknesses. A more recent comparison with human judgments~\cite{seibert2026b} shows that the choice of metric affects how model similarity is interpreted. In an educational setting, Seibert et al.~\cite{seibert2025} instantiated a generic domain model and generated corresponding scenarios for students.

What is missing from these fixed corpora is a way to generate cases for controlled comparisons: holding the structural template fixed while changing the product vocabulary, or varying the structure within one product domain, and evaluating the results under the same protocol. This paper contributes such a generative task, with a known hidden reference model and an explicit evaluation protocol. It complements the human-authored corpora, which remain necessary for testing transfer beyond synthetic cases.



%
%
\section{A Benchmark for Domain Model Extraction from Incomplete Requirements }
\label{sec:solution-concept}
%






To systematically compare different approaches for domain model extraction from incomplete stakeholder descriptions, we need a standardized benchmark. Such a benchmark requires three components: a benchmark dataset, a benchmark task, and a benchmark metric.

The \emph{benchmark dataset} is a synthetic dataset consisting of stakeholder descriptions expressed in natural language, each paired with a known reference domain model in PlantUML. A synthetic dataset provides a controlled environment in which different candidate approaches for domain model extraction can be tested against a clearly defined challenge. This allows a systematic comparison of their performance in handling customer domains expressed in natural language.

The \emph{benchmark task} is a clearly defined challenge that all candidate approaches must perform under comparable conditions. In this case, the task is to extract domain models from stakeholder descriptions, which describe a domain from a customer's perspective in natural language. Each candidate approach receives only the stakeholder descriptions as input and must process the natural language text to identify relevant entities and meaningful relationships between them.

The \emph{benchmark metric} is a quantitative measure of the similarity between the domain models extracted by the candidate approaches and the corresponding reference domain models.

Together, these components provide the foundation for reproducible and comparable evaluations.

\subsection{Generating the Benchmark Dataset}
\label{subsec:dataset-creation}

The benchmark dataset is generated in a multi-step pipeline. We first combine product-line fragments into product-line domain models, which are then instantiated into concrete domain models. From these, we derive the reference domain models by a rule-based reduction. Finally, we generate the stakeholder descriptions that serve as input to the domain model extraction approaches. This section describes each of these steps, followed by an analysis of the contents, quality, and reusability of the resulting dataset.

\subsubsection{Generating Concrete Domain Models from Product-Line Fragments}
\label{subsubsec:dataset-creation-cdms}



\begin{figure}[t]
  \centering
  \begin{minipage}[t]{0.48\linewidth}
    \centering
    \includegraphics[width=\linewidth]{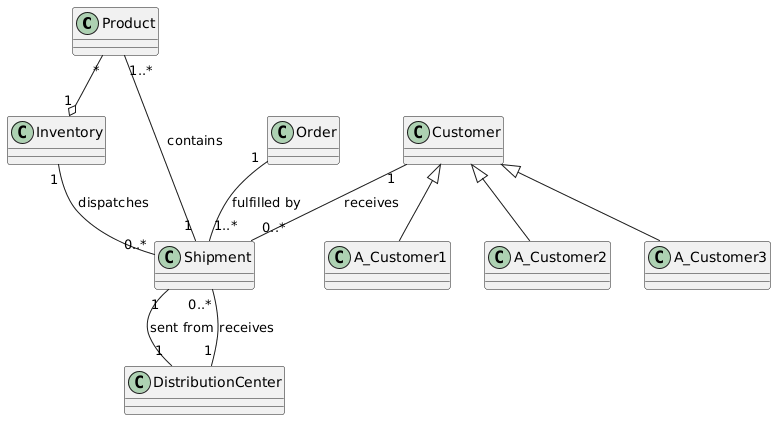}\\[0.5em]
    \caption{A Product-Line Fragment describing the Shipping Side of a Retail Domain.}
    \label{fig:retail-shipping-plf}
  \end{minipage}
  \hfill
  \begin{minipage}[t]{0.48\linewidth}
    \centering
    \includegraphics[width=\linewidth]{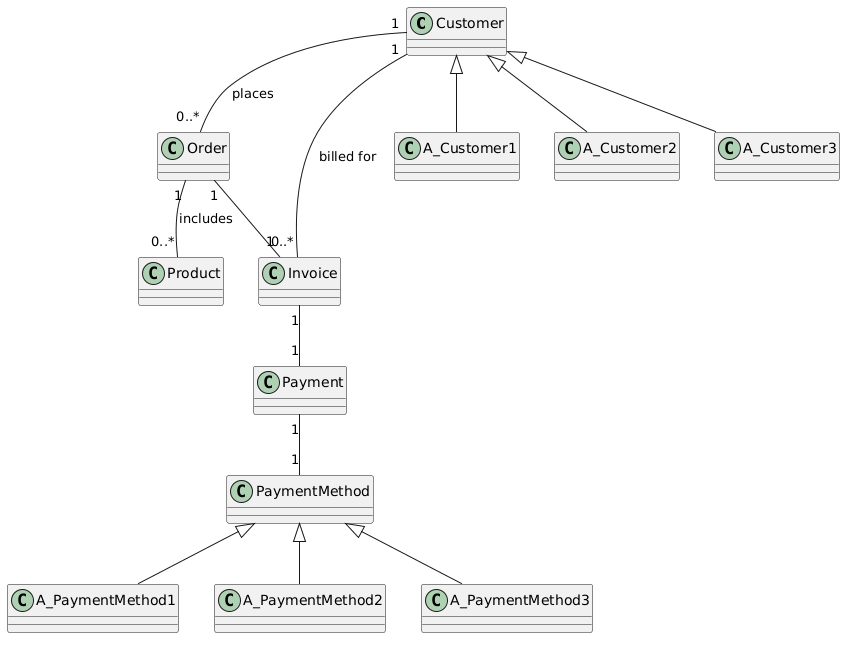}\\[0.5em]
    \caption{A Product-Line Fragment describing the Billing Side of a Retail Domain.}
    \label{fig:retail-billing-plf}
  \end{minipage}
  
  \vspace{1.5em}
  
  \begin{minipage}[t]{\linewidth}
    \centering
    \includegraphics[width=0.8\linewidth]{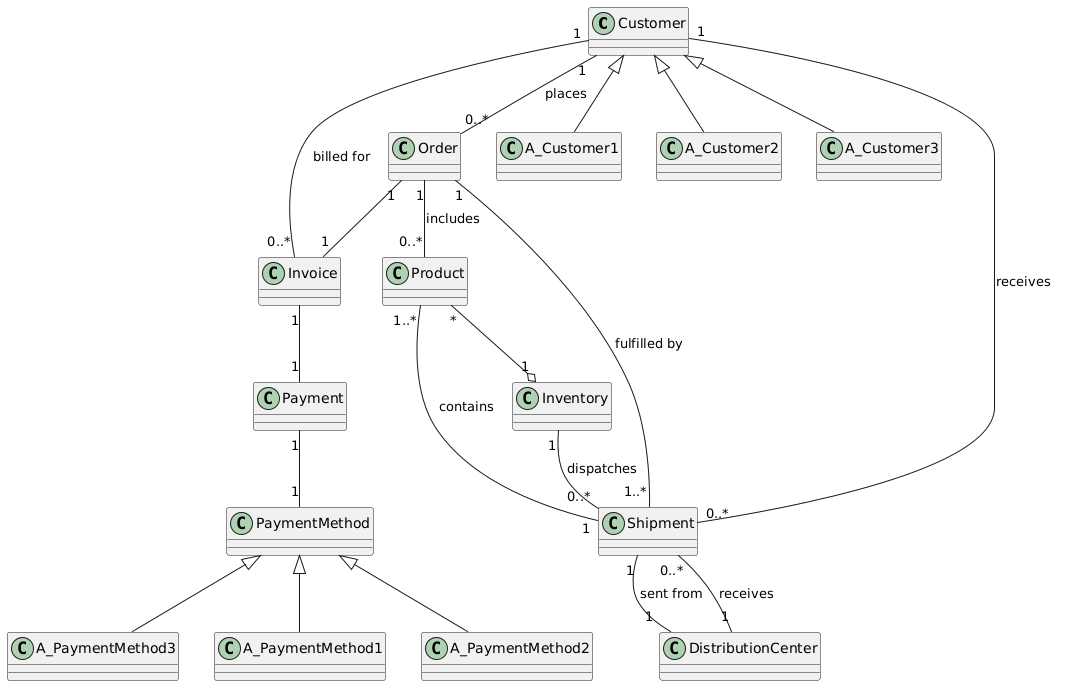}\\[0.5em]
    \caption{Product-line Domain Model obtained by combining them.}
    \label{fig:retail-shipping-billing-pldm}
  \end{minipage}
\end{figure}

The dataset is generated from six initial product-line fragments (PLFs). The six PLFs are domain model blueprints that contain variables. Each PLF describes a partial domain, and two fragments can be merged by identifying the classes they share. For example, the PLF in Fig.~\ref{fig:retail-shipping-plf} models the shipping side of a retail domain with \emph{Product}, \emph{Inventory}, \emph{Order}, \emph{Shipment}, and \emph{DistributionCenter}, while the PLF in Fig.~\ref{fig:retail-billing-plf} models the billing side with \emph{Order}, \emph{Invoice}, \emph{Payment}, and \emph{PaymentMethod}. Both fragments contain \emph{Customer}, \emph{Order}, and \emph{Product}, so combining them yields the product-line domain model in Fig.~\ref{fig:retail-shipping-billing-pldm}. This model contains the classes and relationships of both fragments, with each shared class appearing once, and the relationships from each fragment are retained, such as \emph{Customer} receiving \emph{Shipment} and being billed through \emph{Invoice}. 
   
By combining the six fragments in all possible non-empty combinations, we produce \textbf{63 product-line domain models (PLDMs)}, which is $2^6 - 1$. These models are expressed in PlantUML structured text and contain placeholder variables, rather than concrete domain concepts, e.g., \emph{Product} and \emph{A-PaymentMethod1} (see Fig.~\ref{lst:product-line-domain-model}).

\begin{figure}[htbp]
	\centering
	\begin{minipage}[t]{0.48\textwidth}
		\scriptsize
		\begin{verbatim}
			@startuml
      Customer "1" -- "0..*" Order : places
      Order "1" -- "1" Invoice
      Order "1" -- "0..*" Product : includes
      Invoice "1" -- "1" Payment
      Customer "1" -- "0..*" Invoice : billed for
      Payment "1" -- "1" PaymentMethod
      Customer <|-- A_Customer1
      Customer <|-- A_Customer2
      Customer <|-- A_Customer3
      PaymentMethod <|-- A_PaymentMethod1
      PaymentMethod <|-- A_PaymentMethod2
      PaymentMethod <|-- A_PaymentMethod3
      Product "*" --o "1" Inventory
      Inventory "1" -- "0..*" Shipment : dispatches
      Shipment "1" -- "1" DistributionCenter : sent from
      DistributionCenter "1" -- "0..*" Shipment : receives
      Shipment "1" -- "1..*" Product : contains
      Order "1" -- "1..*" Shipment : fulfilled by
      Customer "1" -- "0..*" Shipment : receives
			@enduml
		\end{verbatim}
		\subcaption{A Product-Line Domain Model in PlantUML.}
		\label{lst:product-line-domain-model}
	\end{minipage}
	\hfill
	\begin{minipage}[t]{0.48\textwidth}
		\scriptsize
		\begin{verbatim}
			@startuml
      Customer "1" -- "0..*" Order : places
      Order "1" -- "1" Invoice
      Order "1" -- "0..*" BabyMonitor : includes
      Invoice "1" -- "1" Payment
      Customer "1" -- "0..*" Invoice : billed for
      Payment "1" -- "1" PaymentMethod
      Customer <|-- NewParent01
      Customer <|-- BabyCareClinic
      Customer <|-- DaycareCenter
      PaymentMethod <|-- CreditCard
      PaymentMethod <|-- BankTransfer
      PaymentMethod <|-- DigitalWallet
      BabyMonitor "*" --o "1" Inventory
      Inventory "1" -- "0..*" Shipment : dispatches
      Shipment "1" -- "1" DistributionCenter : sent from
      DistributionCenter "1" -- "0..*" Shipment : receives
      Shipment "1" -- "1..*" BabyMonitor : contains
      Order "1" -- "1..*" Shipment : fulfilled by
      Customer "1" -- "0..*" Shipment : receives
			@enduml
		\end{verbatim}
		\subcaption{A Concrete Domain Model in PlantUML.}
		\label{lst:concrete-domain-model}
	\end{minipage}
	\caption{Product-Line Domain Model and Concrete Domain Model for Product \emph{BabyMonitor} in PlantUML Notation.}
	\label{fig:listings-side-by-side}
\end{figure}

\begin{figure}[!t]
  \centering
  \IfFileExists{./img/pipeline.pdf}{%
    \includegraphics[width=\columnwidth]{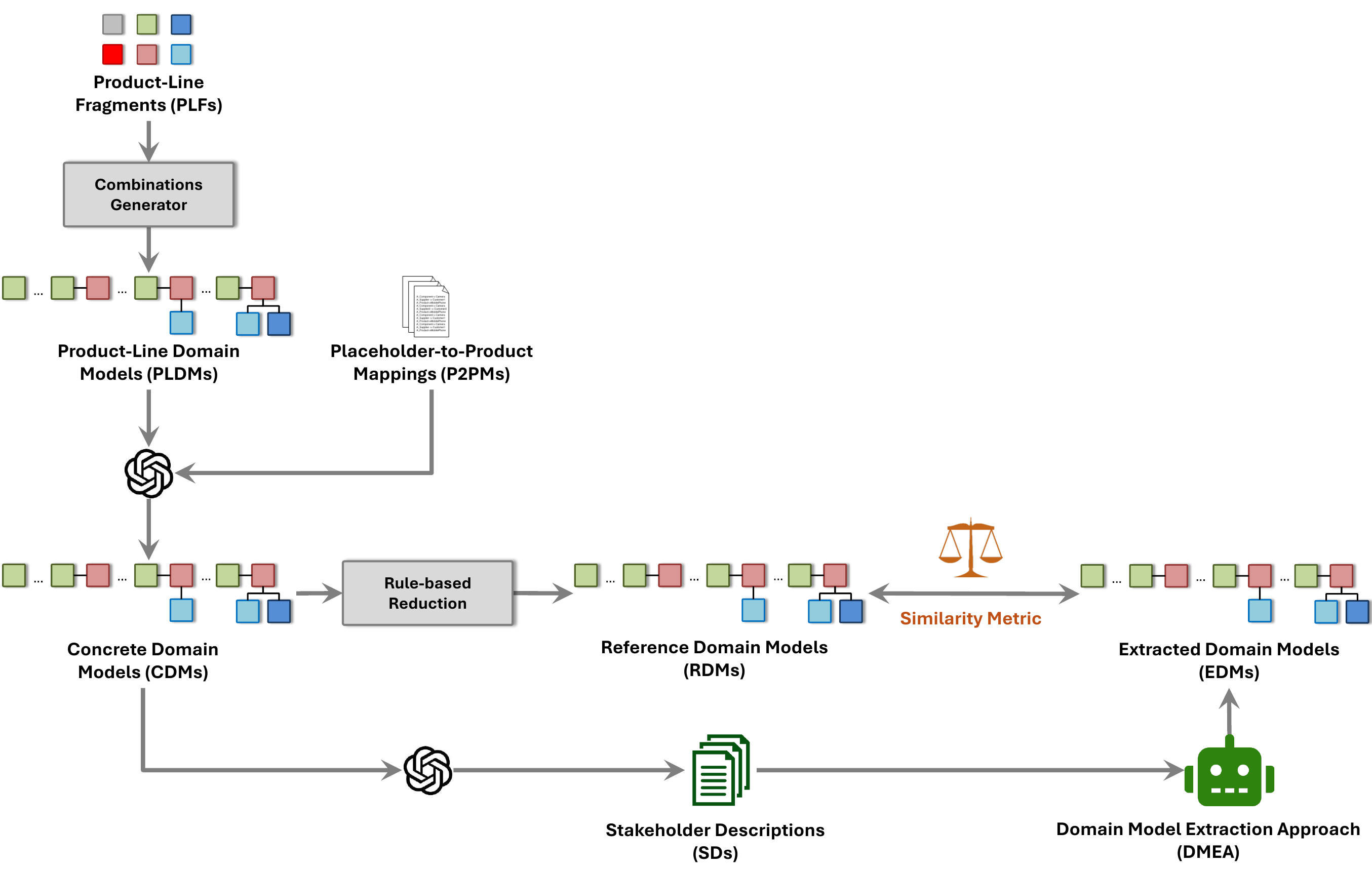}%
  }{%
    \fbox{\parbox[c][1.6cm][c]{0.89\columnwidth}{\centering\small
      Model fragments and product mappings yield a concrete model.\\[3pt]
      From that model, rule-based reduction yields the reference,
      and an LLM in a stakeholder role produces the description.}}%
  }
  \caption{Benchmark Concept illustrating Dataset Creation Pipeline, Application of Domain Model Extraction Approaches, and their Evaluation.}
  \label{fig:pipeline}
\end{figure}

In \cite{seibert2025}, the authors showed with GPT-3.5 that these variables can be replaced with realistic values through prompt-based generation, yielding coherent and semantically consistent domain models. Inspired by this approach, we design a structured prompt that instructs an LLM, here GPT-4, to fill in the values for a given product. The prompt requires semantic coherence: generated components and subtypes must fit the target product, e.g., for ''Product: BabyMonitor'', the LLM might generate ''A-PaymentMethod1: CreditCard''. Executing this prompt across \textbf{16 placeholder-to-product mappings (P2PMs)} instantiates the 63 PLDMs and yields \textbf{1,008 concrete domain models (CDMs)} (see Fig. \ref{lst:concrete-domain-model} for an example). Fig. \ref{fig:pipeline} depicts the full benchmark concept with the dataset creation pipeline, application of the domain model extraction approaches, and evaluation of their performance according to a defined similarity metric.

\subsubsection{Deriving the Reference Domain Model}
\label{subsubsec:dataset-creation-rdms}


Instance-level examples are an important aspect of CDMs. Creating a good domain model requires the human expert (or the tool) to abstract the entities and relationships to a level that encapsulates an abstract representation of the domain. Thus, for the model extraction to work, instance-level examples should not be part of the RDM.

\begin{figure}[t]
  \centering
  \begin{minipage}[t]{0.55\linewidth}
    \centering
    \includegraphics[width=\linewidth]{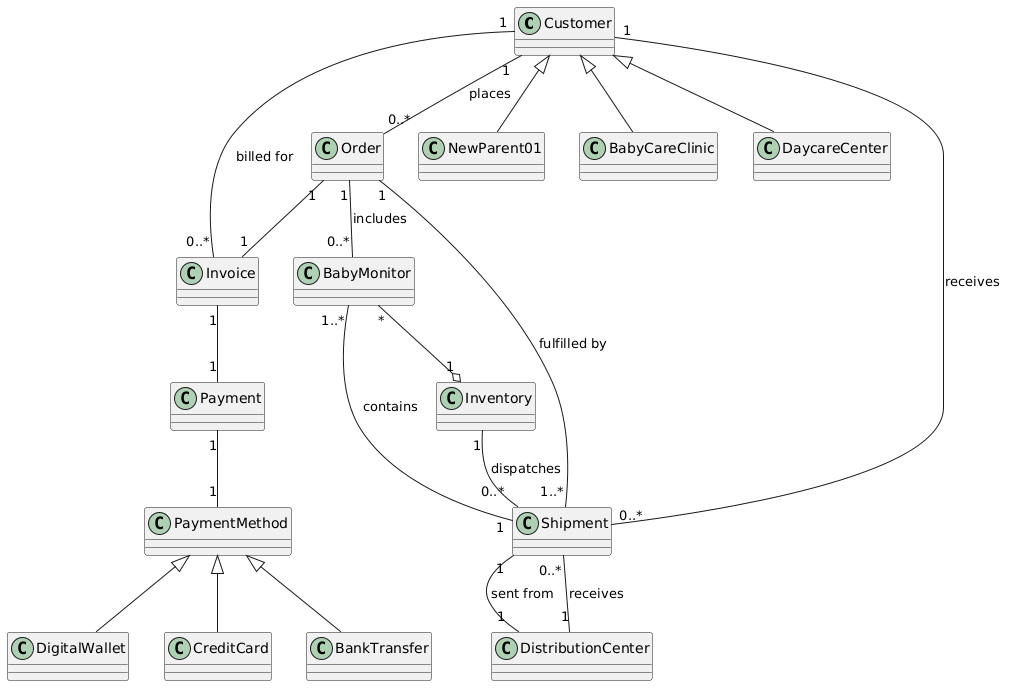}\\[0.5em]
    \caption{Concrete Domain Model (CDM) for the \emph{BabyMonitor} Product.}\label{fig:baby-monitor-cdm}
  \end{minipage}
  \hfill
  \begin{minipage}[t]{0.42\linewidth}
    \centering
    \includegraphics[width=\linewidth]{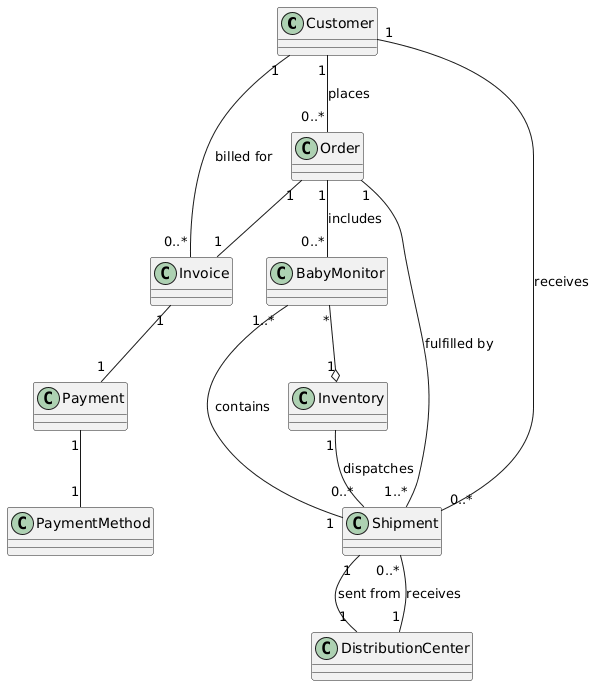}\\[0.5em]
    \caption{Reference Domain Model (RDM) for the \emph{BabyMonitor} Product.}\label{fig:baby-monitor-rdm}
  \end{minipage}
\end{figure}

Consequently, we alter the CDMs using a rule-based reduction, which keeps the core domain concepts and their relationships and removes the concrete specializations that describe individual variants of the domain. In the CDM in Fig.~\ref{fig:baby-monitor-cdm}, the class \emph{Customer} has three concrete subclasses, \emph{NewParent01}, \emph{BabyCareClinic}, and \emph{DaycareCenter}, and the class \emph{PaymentMethod} has three concrete subclasses, \emph{DigitalWallet}, \emph{CreditCard}, and \emph{BankTransfer}. The RDM in Fig.~\ref{fig:baby-monitor-rdm} omits these six subclasses together with their generalization relationships, while the superclasses remain. All other classes, associations, and multiplicities are retained unchanged, so the RDM preserves the generic structure of the order, invoice, payment, shipment, and inventory processes.

\subsubsection{Generating Incomplete Stakeholder Descriptions}
\label{subsubsec:dataset-creation-sds}



We prompt an LLM, here GPT-4, with the previously generated CDMs to produce natural language SDs. Each prompt instructs the LLM to take the perspective of a customer and describe a plausible situation that reflects the structure and semantics of the underlying domain model. High-temperature sampling makes the output more diverse and less predictable, so the texts contain a certain level of imprecision, or noise, which we intentionally retain. For example, relationships or multiplicities may be described only vaguely, or structural details may be omitted. We regard this as beneficial: real customers rarely articulate their mental models in perfect alignment with a formal domain model, so the imprecision adds realism and makes model extraction more representative of real-world conditions.

The prompt for generating the stakeholder description text is formulated as follows: \textit{Take the perspective / the role of a customer who is also an expert in his domain. The customer wants to explain his domain which is provided in the following domain model (...). As the customer explains his domain he also wants to motivate why the entities are useful, required or why they need to be included in the model (...). The following example demonstrates (...).}

Using this prompt with GPT-4, we obtained 1,008 stakeholder descriptions such as this one: \textit{In our baby product and services business, efficiency and trust are paramount considerations for our customer base that includes new parents, baby care clinics, and daycare centers. Given the sensitivity of our audience's needs, it's crucial to have a model that supports a smooth operational flow from sourcing products to ensuring their delivery.} 

\textit{Customers such as NewParent01, BabyCareClinics, and DaycareCenters place orders for products such as BabyMonitors, which are essential for ensuring the safety and monitoring of infants. Each order generates an Invoice, which is a critical document for billing and record-keeping purposes. The association between the Customer and the Invoice directly ("billed for") reflects the importance of transparency and accountability in financial transactions in our business.}

\textit{Orders also need to include specific products; in this case, 'includes' BabyMonitors, which are tracked in our Inventory. Managing the inventory is crucial as it helps in tracking product availability and ensuring timely dispatch through Shipment from our DistributionCenter. The relationship between Inventory and Shipment is streamlined by "dispatches" link, enabling an organized flow of goods to customers.}

\textit{Payments for these orders are facilitated through flexible PaymentMethods including CreditCard, BankTransfer, and DigitalWallet catering to the diverse preferences of our customers. This flexibility is particularly beneficial for ensuring that transactions are seamless and do not form a barrier to accessing essential baby care products.}

\textit{Invoices are directly associated with Payments, which must be conducted using an approved PaymentMethod. This association is critical to ensure financial security and provide different payment options catering to individual customer needs.}

\textit{The Delivery or Shipment of orders is a critical component and is why having a robust distribution system involving DistributionCenters is included in the model. DistributionCenters ensure that products like BabyMonitors are dispatched and received efficiently. The Shipment is fulfilled by linking Orders directly to Shipment, ensuring each order is correctly fulfilled and received by the customer ("receives").}

\textit{Overall, including these entities in our domain model is crucial for enhancing service delivery, ensuring product availability, automating billing and payment processes, and maintaining a high trust level with customers who depend on our products for their critical baby care needs.}


Note that the RDM specifies that one \emph{Order} is fulfilled by one or more \emph{Shipments} (multiplicity \emph{1..*}), but the SD never states this. It says only that the ``Shipment is fulfilled by linking Orders directly to Shipment,'' without saying how many shipments an order can have. This missing cardinality exemplifies incompleteness: a fact present in the model is left implicit in the text. By contrast, the omission of the concrete subclasses \emph{NewParent01}, \emph{BabyCareClinic}, \emph{DaycareCenter}, \emph{CreditCard}, \emph{BankTransfer}, and \emph{DigitalWallet} from the RDM, discussed in the previous section, illustrates abstraction. The RDM keeps only the superclasses \emph{Customer} and \emph{PaymentMethod}, which generalize these specific variants.

\subsubsection{Contents, Quality, and Reusability of the Benchmark Dataset}
\label{subsubsec:dataset-quality}

To illustrate the dataset, we consider one record from the baby-monitor domain. Its SD describes a baby-product retail business from the customer's perspective, covering the customer types, the products they order, and the processes that deliver and bill those orders. Its RDM, shown in Fig.~\ref{fig:baby-monitor-rdm}, is expressed in PlantUML. The RDM contains nine classes, no attributes, and thirteen associations. It is derived from the corresponding CDM, displayed in Fig.~\ref{fig:baby-monitor-cdm} by excluding the concrete customer subclasses \emph{NewParent01}, \emph{BabyCareClinic}, and \emph{DaycareCenter}, and the concrete payment-method subclasses \emph{DigitalWallet}, \emph{CreditCard}, and \emph{BankTransfer}, together with their generalization relationships. The record is linked to the PLDM it instantiates, in which the placeholder \emph{Product} is mapped to the concrete class \emph{BabyMonitor} by the corresponding P2PM.


The dataset comprises 1,008 SD--RDM pairs, organized across 63 PLDMs (constructed from six reusable PLFs) and 16 P2PMs. Every PLDM is instantiated with every P2PM, which separates structural variation from product-domain variation. This enables comparisons across product domains with fixed structures and across structures within one domain. The PLDMs fall into three predefined complexity categories (small, medium, large) with 21 configurations and 336 cases each. Model size is the number of classes, attributes, and associations (including aggregations and compositions). Table~\ref{tab:dataset} summarizes the composition and complexity of the dataset.

\begin{table}[!t]
  \caption{Composition and Complexity of the Dataset.}
  \label{tab:dataset}
  \centering\footnotesize
  \setlength{\tabcolsep}{3pt}
  \begin{tabular}{@{}p{0.63\columnwidth}r@{}}
    \toprule
    Property & Value \\
    \midrule
    \multicolumn{2}{@{}l}{\textit{Dataset composition}} \\
    PLFs / PLDMs & 6 / 63 \\
    P2PMs & 16 \\
    SD--RDM pairs & 1,008 \\
    Elements per RDM & 11--75 \\
    Small / medium / large cases & 336 / 336 / 336 \\
    \midrule
    \multicolumn{2}{@{}l}{\textit{Complexity distribution}} \\
    Small: PLDMs / cases / elements & 21 / 336 / 8,240 \\
    \quad RDM size (min/med/max) & 11 / 26 / 36 \\
    Medium: PLDMs / cases / elements & 21 / 336 / 14,432 \\
    \quad RDM size (min/med/max) & 37 / 43 / 49 \\
    Large: PLDMs / cases / elements & 21 / 336 / 20,320 \\
    \quad RDM size (min/med/max) & 52 / 60 / 75 \\
    \midrule
    Total: PLDMs / cases / elements & 63 / 1,008 / 42,992 \\
    \quad RDM size (min/med/max) & 11 / 43 / 75 \\
    \bottomrule
  \end{tabular}
\end{table}

Dataset integrity was evaluated through two automated checks. First, file completeness and pairing consistency were assessed by extracting and comparing product-domain identifiers and structural-configuration indices across the CDMs, RDMs, and SDs. The check confirmed 1,008 uniquely identified cases, covering all 63 structural configurations across 16 product domains, without missing artifacts, duplicate identifiers, or filename inconsistencies. Second, all 1,008 RDMs passed PlantUML syntax validation, with no syntax errors reported.



The dataset supports two forms of reuse. Researchers can evaluate extraction approaches on the fixed corpus by comparing models generated from SDs against their corresponding RDMs using the proposed evaluation metric. The corpus can also be extended by introducing a new P2PM, instantiating the existing PLDMs, and generating additional SD--RDM pairs through the pipeline described in Sections~\ref{subsubsec:dataset-creation-rdms} and \ref{subsubsec:dataset-creation-sds}.


\subsection{Defining the Benchmark Extraction Task}
\label{subsec:task-definition}

The benchmark is a fixed set of 1,008 instances, the dataset presented in Section~\ref{subsec:dataset-creation}, with one extraction task and one scoring protocol. Each instance pairs a SD with the corresponding RDM. The RDMs are published with the dataset, so they are not a withheld test set. Every generator is scored on all instances; scores are computed per diagram (Section~\ref{subsec:scoring}) and averaged over the 1,008 SDs of each generator.

In the extraction task, the approach under test, called the \emph{generator}, receives only the SD and must return a domain model as a PlantUML class diagram. The RDM is hidden from the generator and is used only by the evaluator. In the case of the baby monitor product of Section~\ref{subsec:dataset-creation}, for example, the generator reads a description that never states how  many shipments an order can have, whereas the RDM specifies this multiplicity explicitly. The generator must return one diagram per SD; if it produces none, a placeholder diagram that matches no RDM element is scored instead, so that every SD enters the averages with completeness and precision of zero.

\subsection{Model Matching and Scoring}
\label{subsec:scoring}

Scoring follows the completeness metric of Garaccione et al.~\cite{garaccione2026}, to which we add precision, computed per element type from the same match counts. The metric is implemented by the deterministic evaluator of~\cite{garaccione2026}, used unchanged. It converts both models into the same JSON format and matches classes by name (Levenshtein similarity of at least 0.7 or a listed synonym; the RDMs list no synonyms), attributes only within matched classes, and associations only between pairs of matched classes. As a check, a subset was also scored by the LLM-based evaluator of~\cite{garaccione2026}, which performs the same steps with Claude Sonnet 4.6 and reports the matched elements; its completeness is computed from these match counts by a parser, not taken from the LLM's output.

For element type \(t\), let \(R_t\) and \(G_t\) denote the reference and generated elements, and superscript \(m\) the subset with a match. Completeness \(C_t\) and precision \(P_t\) are defined as: 
\[
  C_t = \frac{|R_t^{m}|}{|R_t|},
  \qquad
  P_t = \frac{|G_t^{m}|}{|G_t|}.
\]

Overall completeness pools all elements of a diagram, dividing all matched by all reference elements; it is therefore weighted by element counts and is not the mean of the three \(C_t\). If a denominator is empty, for an RDM without attributes or a generated model without elements of a type, the score is considered to be undefined and left out of the mean (see Section \ref{subsec:statistics}). Completeness asks how much of the RDM a generator recovers; precision asks how much of the generated model agrees with the RDM. Both measure agreement with the model from which the SD was generated, not modeling correctness in general: since the SDs are incomplete, an element absent from the RDM may still be plausible, yet it counts as a mismatch.

Besides the matched elements, both evaluators report errors in the extracted domain model, each with an error code from the same set of 27 codes defined by Garaccione et al.~\cite{garaccione2026} (Appendix~\ref{app:error-types}). Syntactic errors concern the diagram on its own, such as a class without relationships or an association without a name or multiplicity, while semantic errors concern its agreement with the RDM, such as a missing reference element or a matched association with a different type, multiplicity, or name.


%
%
\section{Evaluation Setup}
\label{sec:evaluation-setup}

We apply the benchmark to four automated generators and three human modelers and score all resulting diagrams with two evaluators. This section describes the candidate approaches (Section~\ref{subsec:candidates}), the evaluators (Section~\ref{subsec:evaluators}), the error types (Section~\ref{subsec:error-taxonomy}), and the statistical analysis per research question (Section~\ref{subsec:statistics}).

\subsection{Candidate Approaches}
\label{subsec:candidates}

The candidate approaches are the approaches under test of the extraction task (Section~\ref{subsec:task-definition}): four automated generators and, as a reference, three human modelers.

\subsubsection{Automated Generators}
\label{subsec:generators}

We evaluate one rule-based and three LLM-based generators. Each receives only the SD and returns a PlantUML class diagram; each ran once on all 1,008 SDs, yielding 4,032 diagrams. The three LLM-based generators returned a diagram for every SD. When it extracts no relationship, the rule-based generator returns a placeholder diagram with two randomly named classes and one association (Section~\ref{subsec:task-definition}); this applies to 126 of the 1,008 SDs (22 of the 164 analyzed SDs). The prompts are summarized in Appendix~\ref{app:prompts}.

\paragraph{Rule-based.} The rule-based generator implements a subset of the heuristic rules of Abdelnabi et al.~\cite{abdelnabi2020} with spaCy~\cite{spacy} (model \texttt{en\_core\_web\_sm}) and uses no LLM. Common and proper nouns become candidate classes; subject--verb--object patterns and dedicated rules derive associations, aggregations, compositions, and generalizations, with multiplicities inferred from the grammatical number of the related terms. The rules extract no attributes.

\paragraph{Few-shot.} The few-shot generator sends a single request to GPT-4o. The system prompt instructs the model to extract attributes, associations, generalizations, aggregations, and compositions; one worked example, an SD with its expected output, precedes the SD under evaluation. The answer is constrained to a strict JSON schema (temperature 1.0, top-p 1.0, at most 2,048 output tokens) and converted to PlantUML.

\paragraph{Multi-Step Iterative Generator (MIG).} MIG follows Yang et al.~\cite{yang2024} and builds the model with GPT-4o-mini in successive prompting steps. It first identifies nouns, classes, attributes, enumerations, and abstract classes to form a partial model. It then identifies the player--role pattern five times (temperature 0.7), summarizes the answers, and integrates the result into the class list. A checker step reviews the model against the SD, its feedback is integrated, and the relationships are identified in a final step. All other steps use temperature 0.

\paragraph{Agent-based.} The agent-based generator, also with GPT-4o-mini (temperature 0.2), pairs two roles. A developer role follows a solution plan (identify entities, determine relationship types and multiplicities, use PascalCase names, omit data types) and returns attributes and relationships in a structured schema. An expert role reviews the solution against a checklist, scores it, and decides whether the developer continues with the listed points, restarts, or ends. The loop ends when the best score reaches 7, or after five iterations without improvement, three invalid answers, or 100,000 tokens. Three worked examples are part of the prompt.

\subsubsection{Human Modelers}
\label{subsec:humans}

Three human modelers, students with domain modeling experience, each modeled the same five SDs, yielding 15 diagrams: \textit{BabyMonitor\_16} (22 RDM elements; the running example of Section~\ref{subsubsec:dataset-creation-sds}), \textit{ActionCamera\_31} (37), \textit{AirPurifier\_28} (38), \textit{ActionCamera\_7} (41), and \textit{Dehumidifier\_23} (53), covering all three size groups. All three received the same instructions, the SD as text, and an empty PlantUML template. Like the generators, they saw neither the RDM nor any score; their diagrams were scored afterwards with the same metric and evaluators. The analyses use the four of these SDs for which all seven candidates have valid reports from both evaluators (Section~\ref{subsec:statistics}). With four SDs per modeler, the human diagrams serve as a reference point for interpreting the generators' scores on the same SDs, not as further candidates in the statistical comparison.

\subsection{Evaluators}
\label{subsec:evaluators}

Both evaluators receive the RDM in a JSON reference format and the candidate diagram converted from PlantUML to the Apollon~V3 JSON format. Both return the matched elements and typed syntax and semantic errors (Section~\ref{subsec:error-taxonomy}); completeness and precision are computed from the matched elements with the formulas of Section~\ref{subsec:scoring}.

\paragraph{Deterministic evaluator.} The deterministic evaluator of Garaccione et al.~\cite{garaccione2026} matches classes by name (Levenshtein similarity of at least 0.7; the reference format allows synonyms, but the RDMs list none), attributes within matched classes, and associations between pairs of matched classes. Each generated element is matched at most once. The deterministic evaluator scores all 4,032 generated and 15 human diagrams.

\paragraph{LLM-based evaluator.} The LLM-based evaluator of~\cite{garaccione2026} uses Claude Sonnet~4.6 through the Anthropic Message Batches API with default sampling parameters and without extended thinking. Its system prompt specifies the input formats, the output schema, and the evaluation procedure of the deterministic evaluator in seven steps (Appendix~\ref{app:llm-evaluator}). As in the deterministic evaluator, each generated element may be matched at most once. The model reports only the matched elements and the errors; completeness and precision are computed from the matches. Each reported match is first checked against the reference, discarding matches to elements that do not exist and repeated matches of the same reference element, and the scores are computed from the remaining matches.

For cost reasons, the LLM-based evaluator scored a subset of 199 SDs with all four generators (796 comparisons), plus the 15 human diagrams. The subset was selected for coverage, not at random: a first selection of 64 SDs takes four SDs per product domain, covers all 63 structural configurations, and includes the five SDs of the human modelers; two seeded expansions add 75 and 60 SDs balanced across domains (details in Appendix~\ref{app:subset}).

A report is valid if it is a parsable JSON object with all required lists. Comparisons without a valid report in the first batch were resubmitted once; the final reports were obtained with an output limit of 64,000 tokens. In the end, 755 of 796 automated comparisons and 14 of 15 human comparisons have a valid report (the missing one is Expert~3 on \textit{AirPurifier\_28}); the remaining failures are mostly answers truncated at the token limit or malformed JSON. In 9 valid reports, the model matched one generated association or attribute to two reference elements, against its instructions. We keep these reports and flag them as warnings; Section~\ref{sec:results} reports their effect.

\subsection{Error Types}
\label{subsec:error-taxonomy}

Besides the matched elements, both evaluators report errors in the generated diagram, each with one of 27 codes (listed in Appendix~\ref{app:error-types}). Syntactic errors concern the diagram on its own, semantic errors its agreement with the RDM. Since completeness and precision already measure whether reference elements are found, the error analysis focuses on what they cannot show.


RQ2 uses seven codes, which describe two kinds of problems. The semantic codes concern associations that count as found for completeness and precision but are modeled differently from the RDM: a different association type (\texttt{associationType}, e.g., a plain association instead of a composition), a different multiplicity (\texttt{associationMultiplicity}), or a different name (\texttt{associationName}). The syntactic codes concern the generated model on its own: an association without a name (\texttt{missingAssociationName}) or without a multiplicity at one of its ends (\texttt{missingAssociationMultiplicity}), a class without any relationship (\texttt{unconnectedClass}), and an attribute whose name contains the name of another class (\texttt{foreignKeyReference}, e.g., \texttt{customerId} instead of an association to \texttt{Customer}). For missing association names and multiplicities, the deterministic evaluator checks plain associations only, while the LLM-based evaluator also checks aggregations and compositions.

The other codes are not used in RQ2. \texttt{missingClass}, \texttt{missingAttribute}, and \texttt{missingAssociation} repeat what completeness measures. The RDMs, and therefore the SDs, contain no attribute types, so every generated attribute without a type raises \texttt{missingAttributeType}; this reflects the benchmark rather than the generators. Of the remaining 16 codes, seven occur fewer than 100 times and nine never occur. All codes that occur enter the agreement analysis of RQ4.

\subsection{Statistical Analysis}
\label{subsec:statistics}

All analyses use the 164 SDs with a valid report for all four generators from both evaluators, so that every result for both evaluators rests on the same 656 generated diagrams. For the human modelers, they use the four SDs on which all seven candidates have valid reports from both evaluators, that is, 12 human and 16 generated diagrams. For comparison with results on the full benchmark, we additionally report the means of the deterministic evaluator on all 1,008 SDs, without statistical tests.

All scores are percentages. Means are reported with two-sided 95\% confidence intervals (Student's $t$). If a per-type score has an empty denominator, that is, the RDM (for completeness) or the generated model (for precision) contains no element of the type, the score is undefined. It is excluded from the mean of that type, and the number of included cases is reported; overall completeness and precision pool all element types and are not affected. Scores from reports flagged as warnings (Section~\ref{subsec:evaluators}) are included.

\paragraph{RQ1 (Quality).} For each evaluator and metric, we report the mean per generator with its 95\% confidence interval. A Friedman test compares the four generators on the 164 SDs, with Kendall's $W$ as effect size; for attribute precision, which is undefined for the rule-based generator because it extracts no attributes, the test covers the three LLM-based generators. Pairwise differences are tested with two-sided Wilcoxon signed-rank tests, with the matched-pairs rank-biserial correlation $r$ as effect size and a Bonferroni correction over the six pairs ($\alpha' = 0.05/6 \approx 0.0083$). The human diagrams are reported descriptively next to the generators' scores on the same four SDs.

\paragraph{RQ2 (Errors).} For each of the seven codes, each generator, and each evaluator, we report the share of diagrams with at least one error of that code, which, unlike the number of errors, does not grow with the size of the model, and the mean number of such errors per diagram. These results are descriptive; no statistical tests are applied.

\paragraph{RQ3 (Size).} The SDs are grouped by the number of elements of their RDM (classes, attributes, and associations) into small (up to 36), medium (37 to 49), and large RDMs (50 or more), with 336 SDs per group in the benchmark and 62, 56, and 46 SDs in the analyzed subset. For each generator and metric, we report the mean per group, Spearman's $\rho$ between RDM size and score, and a Kruskal--Wallis test across the groups with $\varepsilon^2$ as effect size, and we repeat the comparison of RQ1 within each group.

\paragraph{RQ4 (Agreement).} Following Garaccione et al.~\cite{garaccione2026}, we pair the deterministic and the LLM-based result of each diagram. For the scores, we report Pearson's $r$, Spearman's $\rho$, the mean absolute error, the bias (deterministic minus LLM-based), a two-sided Wilcoxon signed-rank test with paired Cohen's $d$, and the share of diagrams whose scores differ by at most 5, 10, and 15\,pp, for the generated diagrams together, per generator, and for the human diagrams. A Bonferroni correction is applied over all tests of each family ($\alpha' = 0.05/40 = 0.00125$ for the generated and $0.05/72 \approx 0.00069$ for the human diagrams); with four SDs, the tests on the human diagrams cannot reach significance (the smallest attainable $p$ is 0.125), so these results are reported descriptively. For the error reports, we record per diagram and code whether each evaluator reports the code at least once, and compute Cohen's $\kappa$ per code, per category, and overall over all codes that occur, together with the number of diagrams flagged by both, by one, or by neither evaluator.

%
\section{Results}
\label{sec:results}
%

We report the results per research question. Unless stated otherwise, all results refer to the 164 SDs scored by both evaluators (656 generated diagrams, Section~\ref{subsec:statistics}); the human modelers are compared with the generators on their four SDs.

\subsection{RQ1: Quality of the Extracted Domain Models}
\label{subsec:res-quality}

The three LLM-based generators reach about the same overall completeness, and they differ clearly in precision; the rule-based generator is far behind on every metric. Table~\ref{tab:res-means} gives the means per generator for both evaluators. With the deterministic evaluator, overall completeness is 53.9\% for few-shot, 55.7\% for MIG, and 55.3\% for the agent, against 4.6\% for the rule-based generator. Overall precision separates the LLM-based generators: the agent reaches 57.4\%, few-shot 50.1\%, and MIG 34.4\%. The LLM-based evaluator gives slightly higher overall scores for every generator but the same ranking. On all 1,008 SDs, the deterministic means are close to those of the 164 SDs (overall completeness 4.6, 52.9, 55.0, and 55.5\%; overall precision 21.6, 50.0, 34.3, and 58.4\% for rule-based, few-shot, MIG, and agent).

\begin{table}[!htbp]
  \caption{Mean Completeness and Precision (\%) per Generator on the 164 SDs, Scored by the Deterministic (Det.) and the LLM-Based Evaluator. Bold: highest value per metric and evaluator. Attribute precision is undefined for the rule-based generator, which extracts no attributes.}
  \label{tab:res-means}
  \centering\footnotesize
\begin{tabular}{@{}lrrrrrrrr@{}}
\toprule
 & \multicolumn{2}{c}{Rule-based} & \multicolumn{2}{c}{Few-shot} & \multicolumn{2}{c}{MIG} & \multicolumn{2}{c}{Agent} \\
\cmidrule(lr){2-3} \cmidrule(lr){4-5} \cmidrule(lr){6-7} \cmidrule(lr){8-9}
Metric (\%) & Det. & LLM & Det. & LLM & Det. & LLM & Det. & LLM \\
\midrule
Overall completeness & 4.6 & 5.8 & 53.9 & 54.7 & \textbf{55.7} & \textbf{58.2} & 55.3 & 56.1 \\
Class completeness & 10.6 & 12.9 & 74.2 & 75.6 & \textbf{76.8} & \textbf{79.2} & 74.6 & 75.7 \\
Attribute completeness & 0.0 & 0.0 & 39.9 & 42.5 & 38.6 & 47.4 & \textbf{71.7} & \textbf{73.1} \\
Association completeness & 1.2 & 2.2 & 43.6 & 43.5 & \textbf{45.7} & \textbf{45.4} & 32.4 & 32.8 \\
\midrule
Overall precision & 19.2 & 25.0 & 50.1 & 51.1 & 34.4 & 35.9 & \textbf{57.4} & \textbf{58.4} \\
Class precision & 29.1 & 35.5 & 61.1 & 62.5 & 76.1 & 78.5 & \textbf{90.8} & \textbf{92.4} \\
Attribute precision & -- & -- & \textbf{39.1} & \textbf{42.0} & 9.3 & 11.5 & 30.7 & 31.6 \\
Association precision & 3.4 & 7.8 & 43.4 & 44.2 & 44.4 & 44.1 & \textbf{77.0} & \textbf{78.4} \\
\bottomrule
\end{tabular}

\end{table}

\begin{figure}[!htbp]
  \centering
  \includegraphics[width=0.9\textwidth]{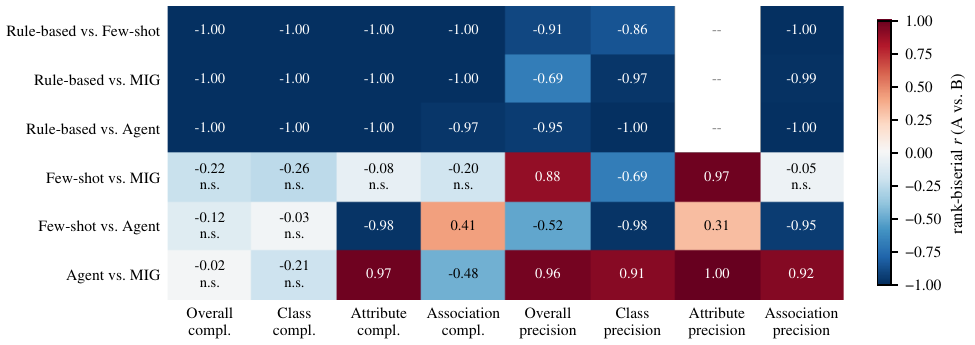}
  \caption{Pairwise Comparison of the Generators (Deterministic Evaluator, 164 SDs). Each cell gives the rank-biserial correlation $r$ of the Wilcoxon signed-rank test for ``A vs.\ B''; $r > 0$ means A scores higher. n.s.: not significant after Bonferroni correction over the six pairs. The LLM-based evaluator gives the same pattern (Appendix~\ref{app:detailed-results}).}
  \label{fig:res-effects}
\end{figure}

The Friedman tests reject equal distributions for every metric and both evaluators ($p < .001$), with large effects (deterministic: $W$ between 0.50 for association completeness and 0.80 for association precision; overall completeness 0.61). Figure~\ref{fig:res-effects} shows the pairwise effects. The rule-based generator loses every comparison, mostly with $r = -1$, that is, on every SD. Among the LLM-based generators, overall and class completeness do not differ significantly after correction with the deterministic evaluator; the largest difference, few-shot against MIG, is 1.8\,pp ($r = -0.22$). The LLM-based evaluator finds this difference significant (3.5\,pp, $r = -0.32$, $p_{\mathrm{Bonf}} = 0.004$), still a small effect. Behind the equal overall completeness lie different profiles: the agent finds far more attributes (71.7\% against 39.9 and 38.6\%; $r = 0.97$ against MIG) but fewer associations (32.4\% against 43.6 and 45.7\%; $r = -0.48$ against MIG). The agent is also the most precise on classes (90.8\%) and associations (77.0\%), while MIG generates many elements without a counterpart in the RDM (attribute precision 9.3\%). The agent's higher overall precision is a large effect against both MIG ($r = 0.96$, $+22.9$\,pp) and few-shot ($r = 0.52$, $+7.2$\,pp).

On the four SDs of the human modelers (Table~\ref{tab:res-humans}), the experts reach an overall completeness of 37.4, 70.5, and 49.2\% (deterministic), the range of the LLM-based generators on the same SDs (54.7 to 65.2\%). Their overall precision (47.2 to 59.3\%) is also comparable. With four SDs, these values indicate that the task is not trivially solved by humans either, but they do not support a ranking. On the running example \textit{BabyMonitor\_16} (Section~\ref{subsubsec:dataset-creation-sds}), overall completeness ranges from 36.4\% (agent) to 81.8\% (MIG) among the LLM-based generators and from 63.6 to 86.4\% among the experts (deterministic evaluator); a single SD can thus rank the candidates differently from the means, which is why the benchmark compares approaches over many SDs.

\begin{table}[!htbp]
  \caption{Overall Completeness and Precision (\%) on the Four SDs Modeled by All Three Human Modelers, Scored by Both Evaluators (Descriptive). Bold: highest value per row.}
  \label{tab:res-humans}
  \centering\footnotesize
\begin{tabular}{@{}llrrrrrrr@{}}
\toprule
Metric (\%) & Evaluator & Rule-based & Few-shot & MIG & Agent & Expert 1 & Expert 2 & Expert 3 \\
\midrule
Overall completeness & Det. & 1.4 & 54.7 & 59.6 & 65.2 & 37.4 & \textbf{70.5} & 49.2 \\
 & LLM & 1.4 & 51.4 & 63.5 & 67.5 & 39.5 & \textbf{68.2} & 54.6 \\
Overall precision & Det. & 10.7 & 52.7 & 45.0 & 55.5 & \textbf{59.3} & 47.2 & 49.4 \\
 & LLM & 10.7 & 49.0 & 47.5 & 57.1 & \textbf{64.5} & 45.4 & 56.1 \\
\bottomrule
\end{tabular}

\end{table}

\FloatBarrier
\subsection{RQ2: Error Types in the Extracted Domain Models}
\label{subsec:res-errors}

\begin{figure}[!htbp]
  \centering
  \includegraphics[width=0.85\textwidth]{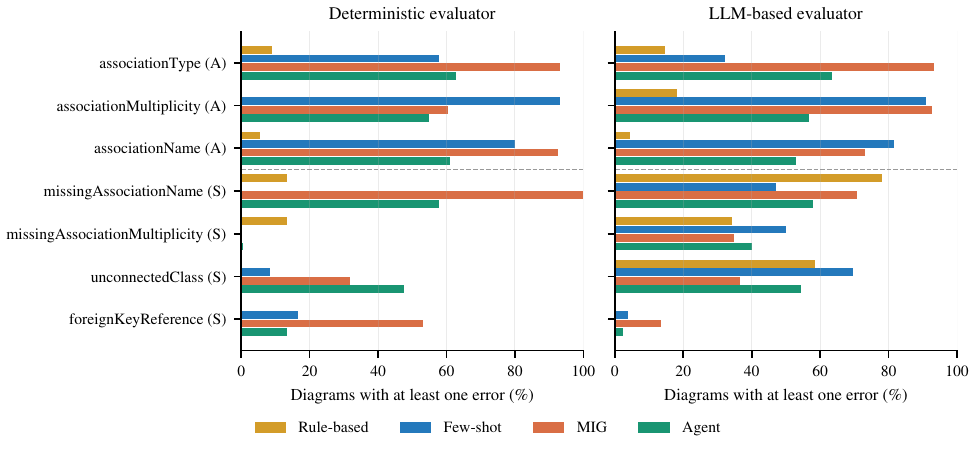}
  \caption{Share of Diagrams with at Least One Error of Each Code (164 SDs per generator). (A): matched association modeled differently from the RDM (semantic); (S): ill-formed model (syntactic). The exact values are in Appendix~\ref{app:detailed-results}.}
  \label{fig:res-errors}
\end{figure}

The error reports show that a found association is often modeled differently from the RDM, and that each generator has its own typical errors (Figure~\ref{fig:res-errors}). With the deterministic evaluator, 95.7\% of the few-shot, 97.0\% of the MIG, and 67.1\% of the agent diagrams contain at least one matched association with a different type, multiplicity, or name. Few-shot mostly differs in multiplicities (93.3\% of its diagrams), MIG in association types (93.3\%) and names (92.7\%), and the agent in all three to a similar degree (54.9 to 62.8\%). The rule-based generator rarely shows these errors (9.1\%) because it finds almost no associations (association completeness 1.2\%): the codes can only be raised for associations that are found.

The syntactic codes show how far the generated diagram is a well-formed model on its own. MIG omits the association names in every diagram, and the agent in 57.9\%; the agent and MIG also leave classes unconnected (47.6 and 31.7\% of their diagrams), and MIG models references as attributes (\texttt{foreignKeyReference}, 53.0\%). According to the deterministic evaluator, few-shot produces the best-formed models: it names every plain association and gives every multiplicity. The syntactic errors of the rule-based generator (13.4\% of its diagrams) stem from its placeholder diagrams (Section~\ref{subsec:generators}).

The two evaluators agree on the semantic codes for most generators. The main exceptions are few-shot association types (57.9\% deterministic, 32.3\% LLM-based) and MIG multiplicities (60.4 against 92.7\%). On the syntactic codes they differ strongly: the LLM-based evaluator reports at least one syntactic error of groups S in 92.7 to 100\% of the diagrams of every generator, mainly missing names and multiplicities, which it also checks on aggregations and compositions (Section~\ref{subsec:error-taxonomy}), and unconnected classes. The generator profiles above therefore rest mainly on the semantic codes; Section~\ref{subsec:res-agreement} quantifies the agreement per code.

The human modelers also model found associations differently from the RDM: every expert has such an error in at least three of the four diagrams. Their models are, however, well formed in the sense of the codes S: no expert leaves a class unconnected or models a reference as an attribute (deterministic evaluator), while two of them omit multiplicities in every diagram (Appendix~\ref{app:detailed-results}).

\FloatBarrier
\subsection{RQ3: Effect of the Reference Domain Model Size}
\label{subsec:res-size}

\begin{figure}[!htbp]
  \centering
  \includegraphics[width=0.75\textwidth]{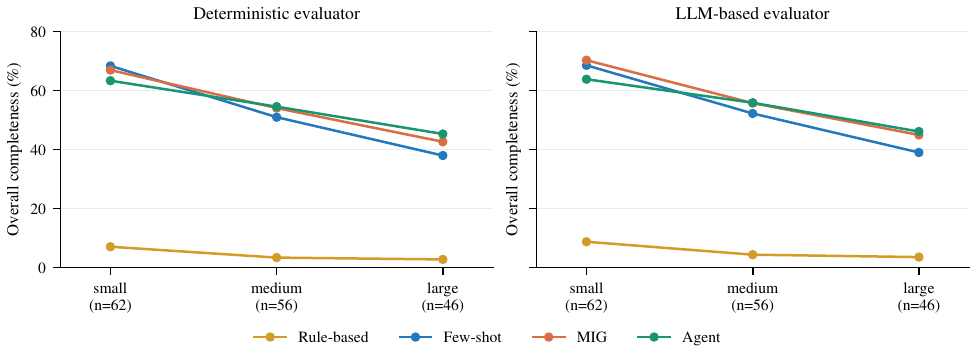}
  \caption{Mean Overall Completeness per RDM Size Group (small: up to 36 elements, medium: 37 to 49, large: 50 or more) for Both Evaluators.}
  \label{fig:res-size}
\end{figure}

Completeness decreases with the size of the RDM for every generator (Figure~\ref{fig:res-size}). With the deterministic evaluator, Spearman's $\rho$ between RDM size and overall completeness is $-0.78$ for few-shot, $-0.62$ for MIG, $-0.47$ for the agent, and $-0.32$ for the rule-based generator (all $p < .001$), with group effects of $\varepsilon^2 = 0.54$, 0.34, 0.14, and 0.07. From small to large RDMs, few-shot loses 30.4\,pp (68.4 to 38.0\%), MIG 24.3\,pp, and the agent 18.1\,pp. Precision does not decrease with size; for the agent it increases ($\rho = 0.41$, $\varepsilon^2 = 0.16$). The LLM-based evaluator gives the same values within 0.04 for $\rho$ and 0.04 for $\varepsilon^2$.

The generators therefore change order with size. On small RDMs, few-shot has the highest mean completeness with the deterministic evaluator (MIG with the LLM-based one), but no LLM-based generator differs significantly from another. On large RDMs, the agent exceeds few-shot by 7.3\,pp ($r = 0.62$, $p_{\mathrm{Bonf}} = 0.002$; LLM-based evaluator 7.1\,pp, $p_{\mathrm{Bonf}} = 0.003$), and with the LLM-based evaluator MIG also exceeds few-shot (6.0\,pp, $p_{\mathrm{Bonf}} = 0.011$). Within every size group, the Friedman test still separates the generators ($W$ = 0.62 to 0.64), mainly because of the rule-based generator.

\FloatBarrier
\subsection{RQ4: Agreement of the Deterministic and LLM-based Evaluators}
\label{subsec:res-agreement}

\begin{figure}[!htbp]
  \centering
  \includegraphics[width=0.7\textwidth]{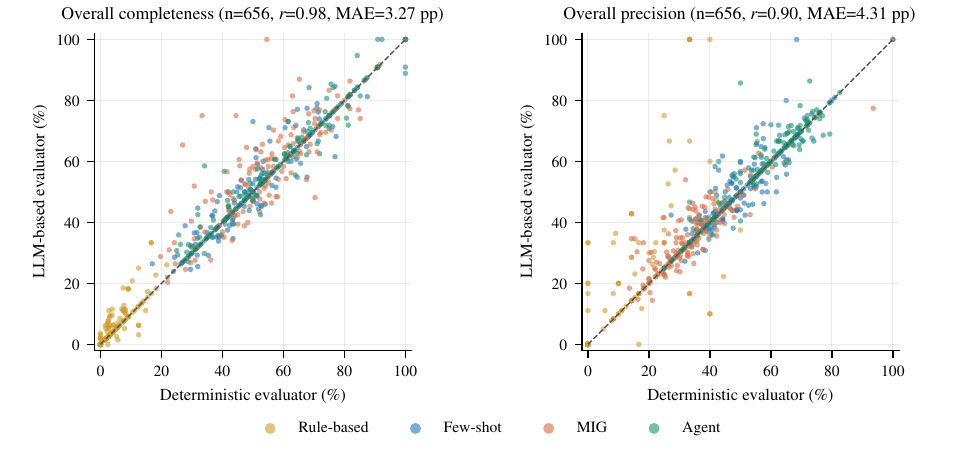}
  \caption{Overall Completeness and Overall Precision of Each Generated Diagram, Scored by the Deterministic ($x$) and the LLM-Based Evaluator ($y$). The dashed line marks equal scores.}
  \label{fig:res-scatter}
\end{figure}

\paragraph{Scores.} The two evaluators give nearly the same completeness and precision (Table~\ref{tab:res-agreement}, Figure~\ref{fig:res-scatter}). For overall completeness, Pearson's $r$ is 0.98 (0.86 to 0.98 per generator), the mean absolute difference 3.27\,pp, and 75.9\% of the diagrams differ by at most 5\,pp; for overall precision, $r = 0.90$ and the mean absolute difference is 4.31\,pp. The LLM-based evaluator scores slightly higher on every metric (bias $-0.25$ to $-3.18$\,pp). This bias is significant after correction for six of the eight metrics, but small ($|d| \le 0.36$); for association completeness and precision it is not. Agreement is lowest for association precision ($r = 0.89$, mean absolute difference 7.34\,pp, 58.6\% within 5\,pp), where the evaluators most often match different associations. Per generator, the bias in overall completeness and precision is significant after correction only for the rule-based generator ($-1.20$ and $-5.73$\,pp), whose few matches make each difference weigh heavily; its overall precision also has the lowest correlation ($r = 0.80$). For the three LLM-based generators, the bias is not significant.

\begin{table}[!htbp]
  \caption{Agreement of the Deterministic and the LLM-Based Evaluator on the Scores of the 656 Generated Diagrams: Pearson's $r$, Spearman's $\rho$, Mean Absolute Error (MAE, pp), Bias (Deterministic minus LLM-Based, pp), Paired Cohen's $d$, and Share of Diagrams (\%) whose Scores Differ by at Most 5, 10, and 15\,pp. $n = 656$ pairs except attribute completeness (588), attribute precision (485), and association precision (456), where the score is undefined for some diagrams. Bold: weakest agreement per column.}
  \label{tab:res-agreement}
  \centering\footnotesize
\begin{tabular}{@{}lrrrrrrrr@{}}
\toprule
Metric & $r$ & $\rho$ & MAE & Bias & $d$ & $\le$5\,pp & $\le$10\,pp & $\le$15\,pp \\
\midrule
Overall completeness & 0.98 & 0.97 & 3.27 & $-$1.34 & $-$0.23 & 75.91 & 92.38 & 96.95 \\
Class completeness & 0.99 & 0.98 & 2.13 & $-$1.81 & \textbf{$-$0.36} & 82.16 & 94.05 & 96.80 \\
Attribute completeness & 0.96 & 0.96 & 3.74 & \textbf{$-$3.18} & $-$0.29 & 81.12 & 89.29 & 90.82 \\
Association completeness & 0.92 & 0.93 & 5.04 & $-$0.25 & $-$0.02 & 66.16 & 82.93 & 89.94 \\
\midrule
Overall precision & 0.90 & 0.92 & 4.31 & $-$2.32 & $-$0.25 & 73.93 & 89.33 & 93.29 \\
Class precision & 0.95 & 0.94 & 3.58 & $-$2.91 & $-$0.32 & 80.18 & 87.80 & 90.40 \\
Attribute precision & 0.97 & 0.96 & 2.47 & $-$2.01 & $-$0.31 & 85.36 & 91.55 & 94.64 \\
Association precision & \textbf{0.89} & \textbf{0.88} & \textbf{7.34} & $-$1.59 & $-$0.11 & \textbf{58.55} & \textbf{76.32} & \textbf{83.77} \\
\bottomrule
\end{tabular}

\end{table}

Seven of the nine LLM-based reports flagged because the model matched one generated element twice (Section~\ref{subsec:evaluators}) fall within the 656 diagrams; one of them, a rule-based diagram, has an overall precision of 109.09\%. Excluding the seven reports changes no generator's mean overall completeness or precision by more than 0.52\,pp, so they are kept.

\begin{figure}[!htbp]
  \centering
  \includegraphics[width=0.85\textwidth]{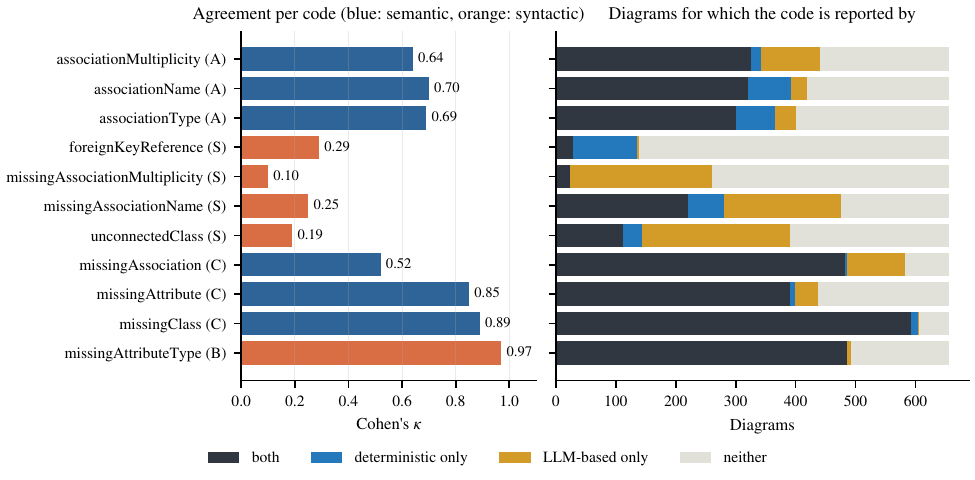}
  \caption{Agreement of the Evaluators per Error Code on the 656 Generated Diagrams: Cohen's $\kappa$ (left) and the Number of Diagrams for Which Both, Only One, or Neither Evaluator Reports the Code (right). Groups: (A) matched association modeled incorrectly, (S) ill-formed model, (C) repeats completeness, (B) induced by the benchmark. Rare codes are omitted.}
  \label{fig:res-kappa}
\end{figure}

\paragraph{Error reports.} On the error codes, the evaluators agree substantially overall ($\kappa = 0.73$), more on the semantic ($\kappa = 0.78$) than on the syntactic codes ($\kappa = 0.57$), and least on the seven codes used in RQ2 ($\kappa = 0.47$). Figure~\ref{fig:res-kappa} shows that the difference lies in the syntactic codes S. On the semantic codes A, $\kappa$ is between 0.64 and 0.70, and on the codes that repeat completeness between 0.52 and 0.89. On the codes S, $\kappa$ is between 0.10 and 0.29, and the disagreement is one-sided. The LLM-based evaluator alone reports missing multiplicities in 238 diagrams, partly on aggregations and compositions that the deterministic evaluator does not check, and unconnected classes in 247 diagrams. The latter are largely false: in 565 of its 1,227 \texttt{unconnectedClass} reports (46\%), the class does take part in a relationship, including all 163 reports on rule-based and 315 of 321 on few-shot diagrams. The deterministic evaluator alone reports foreign-key references in 107 diagrams. Agreement also depends on the generator: overall $\kappa$ is 0.86 for the agent and 0.52 for the rule-based generator, mainly because of the syntactic codes ($\kappa = 0.22$).

\paragraph{Human diagrams.} On the twelve diagrams of the human modelers, the evaluators agree as closely on overall completeness ($r = 0.97$, mean absolute difference 5.53\,pp) and on the error codes ($\kappa = 0.81$, against 0.71 for the generated diagrams of the same four SDs). They agree less on association completeness and precision ($r = 0.75$ and 0.64, mean absolute difference above 10\,pp). With four SDs, none of the score differences is significant after correction (Appendix~\ref{app:detailed-results}).

\FloatBarrier
%
\section{Threats to Validity}
\label{sec:threats-to-validity}
%

\paragraph{Construct validity.} The scores measure agreement with one reference model per case, not correctness. As the SDs are incomplete and classes are matched by name similarity only, plausible alternatives and valid renamings are counted as misses. The scores therefore support comparing approaches rather than assessing an individual model. The SDs were generated by an LLM prompted to explain the domain model, so some name entities and relationships more explicitly than stakeholders typically would. The degree of explicitness is not controlled; as it is determined by the generation prompt, less explicit variants of the benchmark can be generated with the same pipeline. The task nevertheless remains challenging: no candidate, including the human modelers, reaches a mean overall completeness above 71\%. The evaluators differ in scope on the syntactic error codes ($\kappa$ = 0.10--0.29), so RQ2 relies primarily on the semantic codes.

\paragraph{Internal validity.} Each generator and the LLM-based evaluator were run once; small differences, e.g., between MIG and the agent, require repeated runs to be confirmed. The SDs were generated with GPT-4, which may favor the generators based on GPT-4o models. Nine LLM-based reports match a generated element twice; excluding the seven in the analyzed subset changes no mean by more than 0.52\,pp.

\paragraph{Statistical conclusion validity.} Reports are missing mainly due to LLM responses truncated for large models: of the 35 excluded SDs, 21 have a large RDM, so large RDMs are underrepresented (46 of 164 SDs), which primarily affects RQ3. On all 1,008 SDs, the deterministic means deviate by at most 1.0\,pp in overall completeness and 2.4\,pp in overall precision, with MIG and the agent swapping places in overall completeness, where they do not differ significantly. As small differences may be significant with 164 paired SDs, we report effect sizes and correct for multiple testing. The human results (three modelers, four SDs) are descriptive only.

\paragraph{External validity.} The SDs are synthetic, in English, and derived from six PLFs and 16 P2PMs of consumer products; results may not generalize to other structures or to industrial stakeholder texts. The generators are baselines with fixed models and prompts. RQ3 covers only RDM size; effects of domain knowledge or ambiguous information require annotated SDs. The approaches were compared on quality only; the time and cost of the four generators were not recorded. The LLM-based evaluator cost about USD~0.11 per diagram through the batch API, that is, about USD~450 for a single run over all 4,047 diagrams. Since its outputs vary between runs, a reliable evaluation would require several such runs; we therefore restricted it to a single run on a subset of the SDs.

%
%
\section{Conclusions and Future Work}
\label{sec:conclusions-future-work}

We presented a generative benchmark for domain model extraction from incomplete stakeholder descriptions. A pipeline that combines product-line fragments, instantiates them with GPT-4, and derives reference models by rule-based reduction yields 1,008 pairs of stakeholder descriptions and hidden reference domain models. Scoring against the reference by completeness and per-type precision answers the primary research question: reconstructed domain models can be evaluated systematically, and the measurements separate approaches that look similar on one metric. The rule-based generator reaches 4.6\% overall completeness, against 53.9 to 55.7\% for the three LLM-based generators. Among these, the agent-based and multi-step iterative generators are nearly tied on completeness (55.3\% and 55.7\%), but the agent is far more precise on classes (90.8\% vs. 76.1\%) and associations (77.0\% vs. 44.4\%). Precision should be read with care: an element absent from the reference may still be plausible given an incomplete description, so low precision signals disagreement with the reference rather than proven over-modeling.

The error analysis shows that found associations are often modeled with a different type, multiplicity, or name, and that each generator has a characteristic error profile. Completeness falls with reference-model size for every generator, and the ranking of the LLM-based generators changes on large models. The deterministic and LLM-based evaluators produce nearly identical completeness and precision scores, but they disagree on syntactic error codes, so error findings should rest on the semantic codes. Three human modelers on four descriptions reach a wider range of completeness (37.4 to 70.5\%), which suggests the task is hard for people as well, though the sample is too small to support a ranking.

The benchmark is best suited to comparing approaches over many cases rather than grading a single model. Future work should address several limitations: accepting valid alternatives and synonyms in reference models, annotating incompleteness and ambiguity so that size and ambiguity effects can be separated, repeated runs and cost logging, real stakeholder texts in place of GPT-4-generated ones, and an expert-validated ground truth. The LLM-based evaluator's false unconnected-class reports should also be fixed before it is used for error analysis, and the human baseline should be extended beyond four descriptions.

%

\bibliographystyle{unsrt}  
\bibliography{references}  

\appendix
%

\section{Appendix}
\label{sec:appendix}

\subsection{Error Codes}
\label{app:error-types}

Table~\ref{tab:error-types-full} lists all error codes reported by both evaluators, with their group as used in Section~\ref{subsec:error-taxonomy}.

\begin{table}[!htbp]
  \caption{All Error Codes. Groups: A = matched association modeled incorrectly, S = ill-formed model, C = repeats completeness, B = induced by the benchmark, R = rare, N = never occurring. $^{*}$Deterministic evaluator: plain associations only; LLM-based evaluator: also aggregations and compositions.}
  \label{tab:error-types-full}
  \centering\footnotesize
  \setlength{\tabcolsep}{3pt}
  \begin{tabular}{@{}llp{0.46\linewidth}c@{}}
    \toprule
    Category & Code & Raised when & Group \\
    \midrule
    Syntactic & \texttt{missingClassName} & a class has an empty name & R \\
     & \texttt{duplicateClassName} & two classes share a name & R \\
     & \texttt{missingAttributeName} & an attribute has an empty name & N \\
     & \texttt{duplicateAttributeName} & two attributes of a class share a name & N \\
     & \texttt{missingAttributeType} & an attribute has no type & B \\
     & \texttt{invalidAttributeType} & an attribute type is not a primitive or an enumeration & N \\
     & \texttt{enumerationTypeWithAttributes} & an enumeration literal has a type & N \\
     & \texttt{classAsAttributeType} & an attribute is typed with a class & R \\
     & \texttt{unconnectedEnumeration} & an enumeration used as a type is not connected & N \\
     & \texttt{foreignKeyReference} & an attribute name contains another class's name & S \\
     & \texttt{unconnectedClass} & a class has no relationship & S \\
     & \texttt{invalidIntermediateClassConnections} & an association class is not connected to two classes & R \\
     & \texttt{missingAssociationName} & a relationship has no name$^{*}$ & S \\
     & \texttt{missingAssociationMultiplicity} & an association end has no multiplicity$^{*}$ & S \\
     & \texttt{invalidAssociationMultiplicity} & an association end has an invalid multiplicity & R \\
     & \texttt{missingRecursiveAssociationRole} & a recursive association has no role names & R \\
    \midrule
    Semantic & \texttt{missingClass} & a reference class has no match & C \\
     & \texttt{missingAttribute} & a reference attribute has no match & C \\
     & \texttt{missingAssociation} & a reference association has no match, although both of its classes are matched & C \\
     & \texttt{classType} & a matched class has the wrong type & N \\
     & \texttt{attributeType} & a matched attribute has the wrong type & R \\
     & \texttt{associationName} & a matched association has a different name & A \\
     & \texttt{associationMultiplicity} & a matched association has a different multiplicity & A \\
     & \texttt{associationType} & a matched association has a different type & A \\
     & \texttt{forbiddenClass} & a class matches a forbidden class & N \\
     & \texttt{forbiddenAttribute} & an attribute matches a forbidden attribute & N \\
     & \texttt{forbiddenAssociation} & a relationship connects a forbidden pair & N \\
    \bottomrule
  \end{tabular}
\end{table}

\subsection{Prompts of the Generators}
\label{app:prompts}

\paragraph{Few-shot.} The system prompt describes the role (extracting structured information from natural language) and the output format: lists of attributes (entity, attribute), associations, generalizations, aggregations, and compositions. One user--assistant pair follows as a worked example, then the SD under evaluation. The response is constrained to a strict JSON schema.

\paragraph{Multi-Step Iterative Generator.} The steps and their prompts follow Yang et al.~\cite{yang2024}: (1)~noun analysis; (2)~class identification; (3)~attribute identification; (4)~enumeration identification; (5)~abstract class identification; (6)~player--role pattern identification, repeated five times and summarized; (7)~class integration; (8)~checking and integration of the checker's feedback; (9)~relationship identification.

\paragraph{Agent-based.} The developer prompt states the role and a solution plan: understand the business description, identify the key entities, determine the relationship types and multiplicities, write names in PascalCase, omit data types, and produce one connected model. The expert prompt states the role, a checklist for reviewing the solution, a score, and one of three decisions (continue with listed points, restart, end). The checklist has ten items: names of entities and attributes that represent the key concepts of the scenario; relationship types restricted to association, generalization, aggregation, and composition (any other type gives a score of 0); multiplicities in ``1'' and ``*'' notation, which may be left empty; at most one relationship between two entities; consistency with the scenario; clear names; PascalCase entity names; one-word relationship names; and only necessary, abstract elements without instances.

\subsection{Procedure of the LLM-Based Evaluator}
\label{app:llm-evaluator}

The system prompt gives the reference format, the Apollon~V3 diagram format, the output schema, and the following procedure: (1)~extract the diagram's classes and their attributes; (2)~match each reference class to an unmatched diagram class whose name has a Levenshtein similarity of at least 0.7, consuming the matched class; (3)~match attributes within matched classes with the same threshold; (4)~detect forbidden elements; (5)~match each reference association to an unmatched diagram relationship between the matched classes; (6)~report syntax errors; (7)~report semantic errors. The output lists the matched classes, attributes, and associations, the forbidden elements, and the syntax and semantic errors with their codes.

\subsection{Selection of the LLM-Evaluated Subset}
\label{app:subset}

The first selection takes four SDs per product domain (64 SDs), covering all 63 structural configurations and including the five SDs of the human modelers (seed 20261019). Two expansions add 75 and 60 SDs, balanced across domains (seeds 20261021 and 20261022), for 199 SDs in total.

\subsection{Detailed Results}
\label{app:detailed-results}

This section gives further results summarized in Section~\ref{sec:results}.

\begin{figure}[!htbp]
  \centering
  \includegraphics[width=\textwidth]{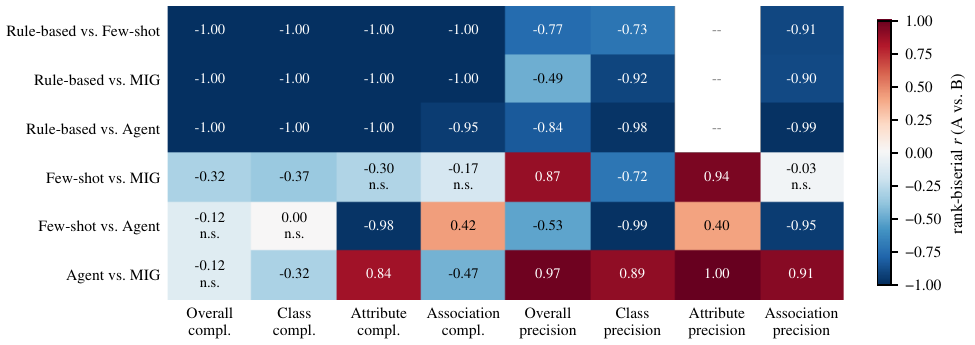}
  \caption{RQ1: Pairwise Comparison of the Generators with the LLM-Based Evaluator (164 SDs); as Figure~\ref{fig:res-effects}.}
  \label{fig:app-effects-llm}
\end{figure}

\begin{table}[!htbp]
  \caption{RQ2: Share of Diagrams (\%) with at Least One Error of Each Code, 164 SDs per Generator, Deterministic (Det.) and LLM-Based Evaluator. Bold: generator with the highest share per code and evaluator.}
  \label{tab:app-errors}
  \centering\footnotesize
\begin{tabular}{@{}lrrrrrrrr@{}}
\toprule
 & \multicolumn{2}{c}{Rule-based} & \multicolumn{2}{c}{Few-shot} & \multicolumn{2}{c}{MIG} & \multicolumn{2}{c}{Agent} \\
\cmidrule(lr){2-3} \cmidrule(lr){4-5} \cmidrule(lr){6-7} \cmidrule(lr){8-9}
Code & Det. & LLM & Det. & LLM & Det. & LLM & Det. & LLM \\
\midrule
\texttt{associationType} & 9.1 & 14.6 & 57.9 & 32.3 & \textbf{93.3} & \textbf{93.3} & 62.8 & 63.4 \\
\texttt{associationMultiplicity} & 0.0 & 18.3 & \textbf{93.3} & 90.9 & 60.4 & \textbf{92.7} & 54.9 & 56.7 \\
\texttt{associationName} & 5.5 & 4.3 & 79.9 & \textbf{81.7} & \textbf{92.7} & 73.2 & 61.0 & 53.0 \\
\midrule
\texttt{missingAssociationName} & 13.4 & \textbf{78.0} & 0.0 & 47.0 & \textbf{100.0} & 70.7 & 57.9 & 57.9 \\
\texttt{missingAssociationMultiplicity} & \textbf{13.4} & 34.1 & 0.0 & \textbf{50.0} & 0.0 & 34.8 & 0.6 & 40.2 \\
\texttt{unconnectedClass} & 0.0 & 58.5 & 8.5 & \textbf{69.5} & 31.7 & 36.6 & \textbf{47.6} & 54.3 \\
\texttt{foreignKeyReference} & 0.0 & 0.0 & 16.5 & 3.7 & \textbf{53.0} & \textbf{13.4} & 13.4 & 2.4 \\
\bottomrule
\end{tabular}

\end{table}

\begin{table}[!htbp]
  \caption{RQ2: Share of Diagrams (\%) with at Least One Error of Each Code on the Four SDs Modeled by All Three Human Modelers; Deterministic Evaluator, LLM-Based Evaluator in Brackets. With four diagrams per candidate, each diagram is 25\,pp.}
  \label{tab:app-errors-humans}
  \centering\footnotesize
  \setlength{\tabcolsep}{4pt}
\begin{tabular}{@{}lrrrrrrr@{}}
\toprule
Code & Rule-based & Few-shot & MIG & Agent & Expert 1 & Expert 2 & Expert 3 \\
\midrule
\texttt{associationType} & 0 (0) & 25 (25) & 100 (100) & 75 (75) & 25 (25) & 50 (50) & 100 (75) \\
\texttt{associationMultiplicity} & 0 (25) & 75 (100) & 75 (100) & 50 (75) & 100 (100) & 75 (75) & 75 (100) \\
\texttt{associationName} & 0 (0) & 75 (75) & 75 (75) & 50 (75) & 50 (75) & 75 (75) & 50 (75) \\
\midrule
\texttt{missingAssociationName} & 25 (75) & 0 (25) & 100 (75) & 75 (25) & 100 (75) & 25 (50) & 100 (75) \\
\texttt{missingAssociationMultiplicity} & 25 (50) & 0 (75) & 0 (50) & 0 (50) & 25 (25) & 100 (100) & 100 (100) \\
\texttt{unconnectedClass} & 0 (50) & 25 (75) & 50 (100) & 75 (50) & 0 (75) & 0 (25) & 0 (50) \\
\texttt{foreignKeyReference} & 0 (0) & 0 (0) & 50 (0) & 25 (0) & 0 (0) & 0 (0) & 0 (0) \\
\bottomrule
\end{tabular}

\end{table}

\begin{table}[!htbp]
  \caption{RQ4: Agreement of the Two Evaluators on the Scores of the Twelve Human Diagrams (Four SDs): Pairs ($n$), Pearson's $r$, Mean Absolute Error (MAE, pp), Bias (Deterministic minus LLM-Based, pp), and Share of Diagrams (\%) within 5, 10, and 15\,pp. No difference is significant after correction.}
  \label{tab:app-agreement-humans}
  \centering\footnotesize
\begin{tabular}{@{}lrrrrrrr@{}}
\toprule
Metric & $n$ & $r$ & MAE & Bias & $\le$5\,pp & $\le$10\,pp & $\le$15\,pp \\
\midrule
Overall completeness & 12 & 0.97 & 5.53 & $-$1.73 & 41.67 & 91.67 & 91.67 \\
Class completeness & 12 & 0.99 & 2.47 & $-$1.19 & 66.67 & 100.00 & 100.00 \\
Attribute completeness & 9 & 0.98 & 1.71 & $-$1.71 & 88.89 & 88.89 & 88.89 \\
Association completeness & 12 & 0.75 & 10.26 & $-$3.71 & 33.33 & 66.67 & 75.00 \\
\midrule
Overall precision & 12 & 0.88 & 6.74 & $-$3.36 & 41.67 & 83.33 & 83.33 \\
Class precision & 12 & 0.94 & 2.72 & $-$2.07 & 75.00 & 91.67 & 100.00 \\
Attribute precision & 7 & 0.82 & 9.52 & $-$9.52 & 85.71 & 85.71 & 85.71 \\
Association precision & 9 & 0.64 & 10.64 & $-$8.42 & 44.44 & 66.67 & 66.67 \\
\bottomrule
\end{tabular}

\end{table}

\FloatBarrier  


\end{document}